\documentclass[utf8]{FrontiersinHarvard} 

\usepackage{url,hyperref,lineno,microtype,subcaption}
\usepackage[onehalfspacing]{setspace}
\usepackage{array}   
\usepackage{booktabs}
\usepackage{placeins}

\usepackage{siunitx}
\usepackage{multirow}
\usepackage{wrapfig}
\usepackage{subfig}
\usepackage{subcaption}
\usepackage{xcolor}

\def\keyFont{\fontsize{8}{11}\helveticabold }
\def\firstAuthorLast{Sunil Kumar {et~al. 2026}} 
\def\Authors{Sunil Kumar\,$^{1,2}$, S. Krishna Prasad\,$^{1,*}$, Suraj K. Tripathy\,$^{3}$, M. V. Sunil Krishna\,$^{2}$}
\def\Address{$^{1}$Aryabhatta Research Institute of Observational Sciences, Nainital, India \\
$^{2}$Department of Physics, Indian Institute of Technology Roorkee, Uttarakhand, India  \\
$^{3}$Space Applications Centre, Indian Space Research Organisation, Ahmedabad, India}
\def\corrAuthor{S. Krishna Prasad}

\def\corrEmail{krishna.prasad@aries.res.in}

\begin{document}
\onecolumn
\firstpage{1}

\title[Damping length comparison]{A comparison of properties of Slow Waves observed along the same line of sight using SDO/AIA and SolO/EUI-HRIEUV} 

\author[\firstAuthorLast ]{\Authors} 
\address{} 
\correspondance{} 

\extraAuth{}

\maketitle


\newcommand{\rev}[1]{\textbf{#1}}

\begin{abstract}

The longitudinal propagating slow waves are damped after traveling a certain length along the coronal loop, the characteristic scale of which is called the damping length. Previous studies have shown that this damping length is caused by thermal conduction, compressive viscosity, radiation, density stratification, and area divergence. More recently, an apparent dependence of the damping length on the observing instrument has been identified. However, this behavior has not yet been statistically explored. Here we utilise co-temporal observations of slow waves from Solar Dynamics Observatory and Solar Orbiter, when the separation between their viewing angles is small (within 10 $\mathrm{degrees}$), to explore this aspect. We identified 20 distinct loops from 12 datasets spanning 11 active regions where propagating slow waves are found. We extracted the wave parameters, time period, velocity, damping length, and relative amplitude from these observations. Our results indicate no statistically significant difference in damping length values for oscillations observed from both the instruments (EUI-HRIEUV and AIA), and may imply a larger contribution to the earlier observed discrepancy from different viewing angles.

\tiny
 \keyFont{ \section{Keywords:Solar Corona, Coronal active regions,  Magnetohydrodynamics - MHD, Slow magnetoacoustic waves, Damping Length  } } 
\end{abstract}

\section{Introduction}
Coronal loops are bright loop-like structures in the solar corona containing dense plasma related to the surrounding \citep{loop_review}. They are regions of low plasma beta, where the magnetic pressure dominates over plasma pressure. Long fan-like open loop structures usually rooted in sunspots are called active region fan loops. Slow waves are regularly observed in various types of coronal structures including fan loops.
In the past, extensive observations of slow magnetoacoustic oscillations in coronal loops \citep{de_moortel_2000} were made using Transition Region and Coronal Explorer (TRACE) \citep{TRACE} observations in the 171 $\si{\angstrom}$ (Fe IX) channel. The outward propagating oscillations were found to have periods of 180-420 $\mathrm{seconds}$ and a speed of approximately 70-165 $\mathrm{km\,s}^{-1}$. The authors suggested that the observed slow magnetoacoustic waves propagate along the loop and carry an estimated energy flux of $4 \times 10^2 \mathrm{erg \, cm^{-2} \,s^{-1}}$. \cite{de_moortel_2009} gives a statistical overview of slow-wave parameters observed by many authors. 
\cite{De_moortel_2002} found that loops situated above sunspot umbrae display oscillations with periods close to three minutes, whereas those above penumbrae and other non-sunspot regions (e.g., above plage regions) show periods close to five minutes. In photosphere, Sunspot typically show 5-minute oscillations with strong power \citep{2000_Bellot,2021_Norton,AKS_2010}, whereas at the temperature minimum region, 3-minute oscillation become dominant. This shift occurs because the atmosphere act as an acoustic cut-off for 5-minute oscillations \citep{Bogdan_judge_2006, reznikova2012three,Botha_2011}, preventing them from propagating higher, whereas 3-minute waves continue upward. Hence in corona, propagating slow magnetoacoustic waves with a period of approximately 3-minutes are consistently observed in coronal fan loops rooted in the sunspot umbra \citep{De_moortel_2002,2006_Marsh,reznikova2012three,Jess_2012, 2023_Ananya}.

Slow waves are also observed in different solar features, like polar plumes, spicules, and on-disk plumes \citep{Deforest_Gurman_1998, Zaqarashvili_2007, 2012_Krishna, Upasna_2025}. \cite{prasad_2012} searched for propagating disturbances in open-loop structures at three different locations: an offlimb loop structure, an on-disk plume-like structure, and the plume/interplume regions at the north pole of the Sun. Power maps constructed in three different ranges of periods, showed that long-period power is significant up to comparatively larger distances along the loop. The authors find that amplitude and damping length are lower in hotter channels, showing temperature dependence. They concluded that these disturbances are more likely signatures of slow-mode waves than quasi-periodic high-speed upflows. Using a simple slow-wave model, they suggest that their observations agree with thermal conduction damping of waves in coronal loops. 

In addition to thermal conduction, there are other factors that influence the slow wave amplitude, including compressive viscosity, radiation, density stratification, and area divergence \citep{Damp_Moortel,damp_Moortel_2, de_moortel_2009}. \cite{Prasad_2014} showed that the observed damping in these waves is frequency-dependent. Additionally, their results show a discrepancy in damping between the on-disk and the polar regions, indicating that different damping mechanisms in these regions may be in play due to different physical conditions.

\cite{2019_krishna} studied, for the first time, the dependence of temperature on damping length. In this study, two independent methods, a) Phase tracking method and b) Amplitude tracking method, are used to calculate the damping lengths of several fan-like loop structures. The temperature was derived from the peak location in the corresponding differential emission measure (DEM) curve. The results do not show the decrease in damping length as predicted by the theory. 

More recently, \cite{meadowcroft_2024} studied the damping length of a slow magnetoacoustic wave in a coronal fan with two different instruments, Atmospheric Imaging Assembly (AIA) onboard Solar Dynamics Observatory (SDO) and Extreme Ultraviolet Imager - High Resolution Imager Extreme Ultraviolet (EUI-HRIEUV) onboard Solar Orbiter (SolO). The authors find that the damping length of waves seen by SolO/EUI-HRIEUV is almost twice as large as compared to SDO/AIA. Consequently, the perturbation is seen up to longer distances in EUI. In their observation, the angle of separation between the lines of sight of both instruments is around $19\si{\degree}$. The authors explained that this discrepancy could arise from differences in the instrument response function or different LoS integration of plasma or by the effect of phase mixing due to non-uniform temperature profile along and across the loop. Following this, \cite{Suraj_2025} observed the damping length with two different instruments, SDO/AIA and Hi-C 2.1, for a single loop. In this observation, the line of sight is parallel. They showed that the results do not indicate any notable difference in observed damping lengths by these instruments. The key difference in both these observations is the separation angle between different instruments. More recently, \cite{rebecca_2026} explored the two active regions using SDO/AIA and SolO/EUI-HRIEUV, one where the separation angle between the spacecrafts is around $16.2\si{\degree}$ and another event is where the separation angle is around $2.0\si{\degree}$. 
For the same separation angle, the decay length observed is almost similar for both instruments. But for the different separation angle,
results suggest that the decay lengths observed are not the same. However, the number of such cases identified so far are limited, and we need more statistics to reliably make a statement about the instrument effect on observed parameters, i.e., damping length. We used the same line-of-sight data to neglect the effect of different plasma background motion or different line-of-sight integration of plasma. Here we perform such a study using co-temporal observations from SolO/EUI-HRIEUV and SDO/AIA to explore the prevalence of instrument dependence on slow wave parameters.
We present the observational data sets in section \ref{data}, followed by the methodology in section \ref{methodology}, and finally the results and conclusions of the analysis in section \ref{result}.


\section{Dataset} \label{data}
To assess the instrumental dependence on the damping length of the slow magnetoacoustic waves, we need simultaneous data from two different instruments. For this purpose, we utilised the data from the Solar Dynamics Observatory (SDO) \citep{AIA}, which is in geosynchronous orbit around the Earth, and from Solar Orbiter (SolO) / Extreme Ultraviolet Imager-High Resolution Imager (EUI-HRIEUV) \citep{EUI}, which orbits around the Sun. The EUI-HRIEUV observations used in this work were obtained in the 174 $\si{\angstrom}$ passband. The Atmospheric Imaging Assembly (AIA) onboard SDO has 171 $\si{\angstrom}$ wavelength passband filter whose response function is similar to the EUI 174 $\si{\angstrom}$ passband. AIA has a fixed pixel scale of approximately 420–440 $\mathrm{km\,pixel^{-1}}$ (0.6 $\mathrm{arcsec\,pixel^{-1}}$) and a cadence of 12 $\mathrm{s}$, whereas the pixel scale and cadence of EUI vary depending on the observing configuration. 

In order to find suitable data, we first browsed through all available EUI observations up to Data Release 7.0 (till 2026-03-31), to inspect for the presence of sunspot-rooted open fan loops which are known to host propagating slow magnetoacoustic waves.  As discussed earlier, this study requires observations obtained under nearly the same line-of-sight conditions. Therefore, only datasets for which the separation angle between Solar Orbiter/EUI and SDO was less than 10 $\mathrm{degrees}$ were considered. This threshold limit is not a physical limit, rather it represents the maximum separation angle available in our selected dataset while maintaining nearly similar viewing geometries. 
Furthermore, the EUI datasets with a cadence 15~$\mathrm{s}$ or less and a duration of at least 60 $\mathrm{minutes}$ are selected to ensure sufficient cadence and temporal coverage for analysing slow waves in sunspot-rooted loops which are expected to have a period near 3-minute oscillations. Applying these criteria, we identified 12 datasets corresponding to 11 distinct active regions for further analysis (see Table~\ref{tab:eui_datasets}). Note the first two datasets correspond to the same active region observed at different times. From these datasets, we identified 20 loop structures exhibiting slow magnetoacoustic waves based on the visibility of their oscillatory signatures in the time–distance maps of both instruments, the ability to identify and track the oscillatory ridges, and the persistence of oscillations over an extended duration. These criteria ensured that the wave parameters could be reliably extracted.
The NOAA active region number, observation start time, total observation duration, cadence, and plate scale of each EUI-HRIEUV dataset are listed in table~\ref{tab:eui_datasets}. 

We downloaded the level 2 data of EUI-HRIEUV from "Solar Orbiter Archive". There is EAR\_TDEL for SolO, the time taken for light to travel the distance = (Sun to Earth) - (Sun to Spacecraft). Accordingly, we downloaded the level 1 data of SDO/AIA from Joint Science Operations Center (JSOC) Data Products, ensuring that observations at both spacecrafts' locations originate from the Sun simultaneously.  The AIA data are then processed to level 1.5 using standard procedure $aia\_prep.pro$ (V5.10). We aligned AIA and EUI datasets using the $fg\_rigidalign.pro$ (V1.2) procedure of IDL, by cross-correlating the respective images over multiple iterations, until the residual shift is fraction of a pixel. Additionally, within dataset 1, we notice that every 5th frame is missing for the first 66.67 $\mathrm{minutes}$, so these images (160 frames) are interpolated  by taking a pixel-wise average of adjacent images.

The separation angle $(\alpha_{sep})$ between the observatories, SDO, and SolO, is calculated from the differences in heliographic longitudes ($\mathrm{l}$) and latitudes ($\mathrm{b}$), following \citet{2008_Aschwanden}, using the equation,

\begin{equation}
    \mathrm{\alpha_{sep} = arccos[cos(l_{SDO}- l_{SolO}) \, cos(b_{SDO}-b_{SolO}) ].}
\end{equation}

The center of the target sunspot within each active region, is noted at the start time of the observation, in terms of heliographic stonyhurst longitude $\phi$, and latitude $\theta$. This geometric center is determined from the Level 1.5 SDO/HMI continuum data by calculating the area-weighted centroid of the sunspot boundary identified from an intensity threshold contour. The separation angle and the coordinates of the sunspot centre for each dataset are also provided in Table~\ref{tab:eui_datasets}.

\begin{table}[htbp]
    \centering
    \caption{Details of the selected EUI datasets, including the observation start time, duration, cadence, and pixel scale, are presented. The table also lists the active regions containing the selected sunspot-rooted wave-hosting coronal loops, the heliographic stonyhurst longitude $\phi$ and latitude $\theta$ of the target sunspot center, and the separation angle between the SDO and SolO observatories.}
    \label{tab:eui_datasets}
    \vspace{0.3cm}
    \small
    \setlength{\tabcolsep}{4pt}
    {\renewcommand{\arraystretch}{1.2}
    \begin{tabular}{|
        >{\centering\arraybackslash}p{1.1cm}|
        >{\centering\arraybackslash}p{1.8cm}|
        >{\centering\arraybackslash}p{3.6cm}|
        >{\centering\arraybackslash}p{1.3cm}|
        >{\centering\arraybackslash}p{1.2cm}|
        >{\centering\arraybackslash}p{1.8cm}|
        >{\centering\arraybackslash}p{1.6cm}|
        >{\centering\arraybackslash}p{2.2cm}|
    }
    \hline

    Dataset & Active Region No. & Start Time (EUI) & Duration (min) & Cadence (s) & Plate Scale (km Pixel$^{-1}$) & Separation angle & Sunspot Centre ($\phi, \theta$) \\
    \hline
    1  & AR12893 & 2021-11-05 05:30:00 & 90  & 5  & 305  & $2.1\si{\degree}$ & (-15.6,16.3)\\
    \hline
    2  & AR12893 & 2021-11-05 22:58:15 & 90 & 5  & 307 & $2.0\si{\degree}$  & (-6.2,16.4)\\
    \hline
    3  & AR12957 & 2022-03-03 09:40:00 & 60 &  5  & 195 & $6.8\si{\degree}$ & (-5.8,-13.8)\\
    \hline
    4  & AR12959 & 2022-03-04 10:45:00 & 60 & 5  & 190 & $5.5\si{\degree}$ & (-6.7,-17.4)\\
    \hline
    5  & AR12961 & 2022-03-05 15:20:00 & 60 & 5  & 185 & $4.2\si{\degree}$ & (16.6,-15.0)\\
    \hline
    6  & AR12960 & 2022-03-07 00:31:00 & 100 & 5  & 179 & $3.0\si{\degree}$ & (-28.5,-20.3) \\
    \hline
    7 & AR13262 & 2023-03-29 14:40:00 & 60 &  10 & 140 & $2.7\si{\degree}$ & (15.4,-18.7)\\
    \hline
    8 & AR13913 & 2024-12-04 07:00:11 & 60 & 15 & 320 & $7.5\si{\degree}$ & (11.4,-7.1) \\
    \hline
    9 & AR13917 & 2024-12-10 00:00:11 & 60 & 15 & 328 & $8.6 \si{\degree}$ & (-1.6,-9.2) \\
     \hline
    10 & AR14019 & 2025-03-12 15:30:02 & 60 & 10 & 171 & $6.3\si{\degree}$ &  (-6.9,6.6) \\
    \hline
    11 & AR14020 & 2025-03-12 15:30:02 & 60 & 10 & 171 & $6.3 \si{\degree}$ & (-29.0,19.5)  \\
    \hline
    12 & AR14232 & 2025-10-05 13:00:00 & 60 & 5 & 174 & $10.0 \si{\degree}$ & (40.9,3.3) \\
    \hline
    \end{tabular}
    }
\end{table}


\section{Methodology} \label{methodology}
Since it is common to have multiple loops displaying slow wave signatures in each active region, we limit ourselves to 3 loops to diversify the results. Loop numbers are assigned based on the dataset number with suffixes `a', `b' and `c' used to distinguish the different loops within a dataset. As stated earlier, we identified 20 loops rooted in the sunspot that are hosting the propagating disturbances along the loop.

\subsection{Loop selection}
In order to trace loops, curvilinear slit was manually placed along the boundary of each selected coronal fan loop in the SDO/AIA images.
For better comparison of the slow wave parameters observed by EUI and AIA instruments, we have to select the same loop in both the simultaneous data sets. For this, the EUI image is rebinned to match the pixel scale of the corresponding AIA image. Since the observations were obtained from nearly the same line of sight, the rebinned EUI image was rotated by the angle, CROTA (to match Solar North) and co-aligned with the AIA image, and the slit defined on the AIA image was transferred to the rebinned EUI image. 
The slit coordinates were then transformed back to the original EUI image by reversing the rebinning procedure. This ensured that the slit retained the same location, length, and width as the slit used for the AIA data. The resulting slit was subsequently applied to the co-aligned EUI Level 2.0 images for further analysis. While performing this, for dataset 9, we notice that the loop structures within EUI are slightly misoriented and required a further rotation of $-7$ degrees to align with the structures in AIA. None of the other datasets required any additional correction.

To illustrate the methodology, we use loop 6b as an example (see Figure~\ref{fig:loop}). The loop structure outlined by the solid white curves shown in Figure~\ref{fig:loop}, was used to construct the time–distance map for subsequent analysis following \citet{2012_Krishna}. Figure~\ref{fig:loop} shows the selected loop structure as observed by SolO/EUI-HRIEUV and SDO/AIA. The heliocentric positions of Earth and Solar Orbiter at the time of observation are also shown, obtained using the Solar-MACH tool \citep{Solar_MACH}. The position of SDO is similar to that of Earth, as SDO is in a geosynchronous orbit around Earth.


\setcounter{figure}{1}
\setcounter{subfigure}{0}
\begin{subfigure}
\setcounter{figure}{1}
\setcounter{subfigure}{0}
    \centering
    \begin{minipage}[b]{0.3\textwidth}
        \includegraphics[width=\linewidth, height= \linewidth]{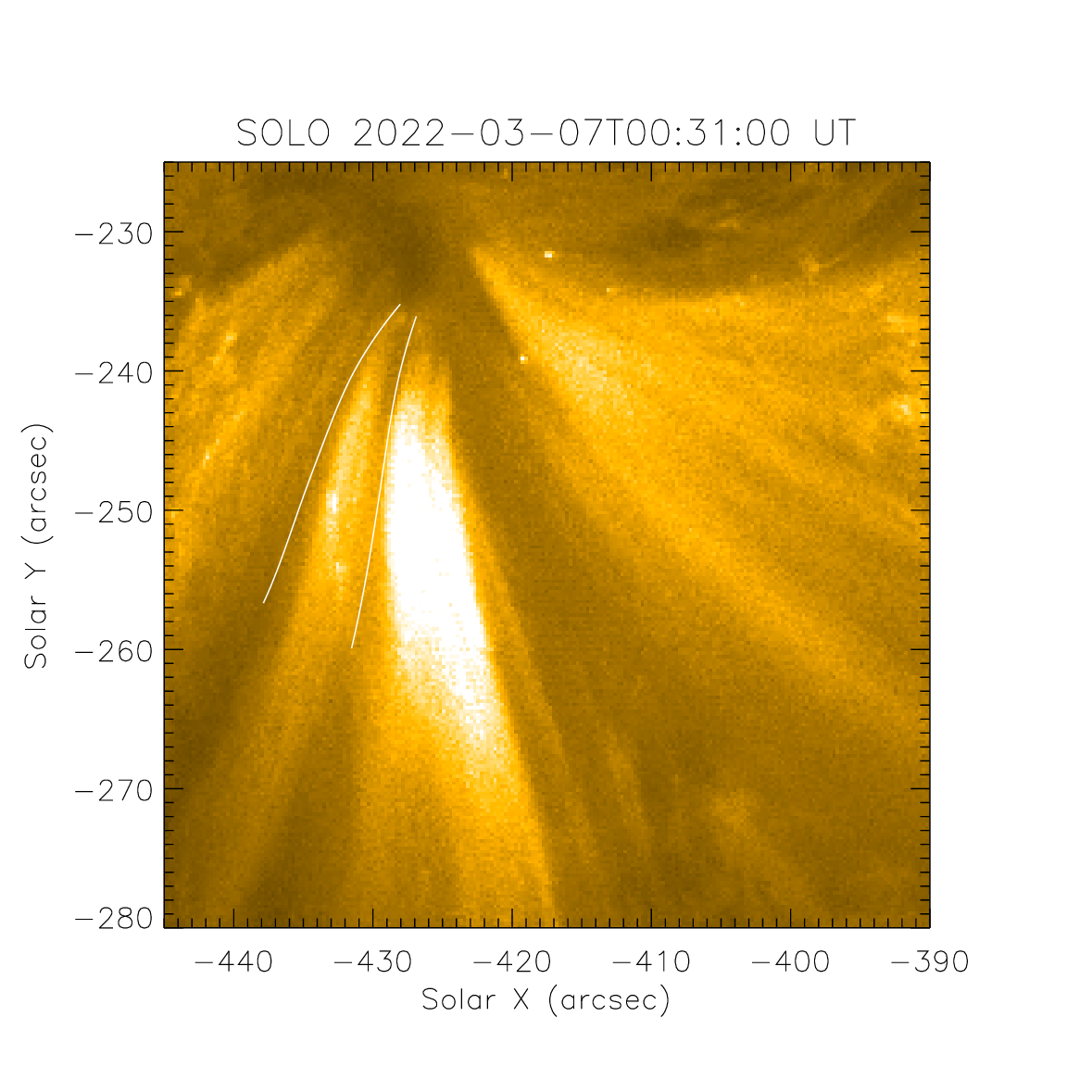}
    \end{minipage}  
\setcounter{figure}{1}
\setcounter{subfigure}{1}
    \begin{minipage}[b]{0.3\textwidth}
        \includegraphics[width=\linewidth, height= \linewidth]{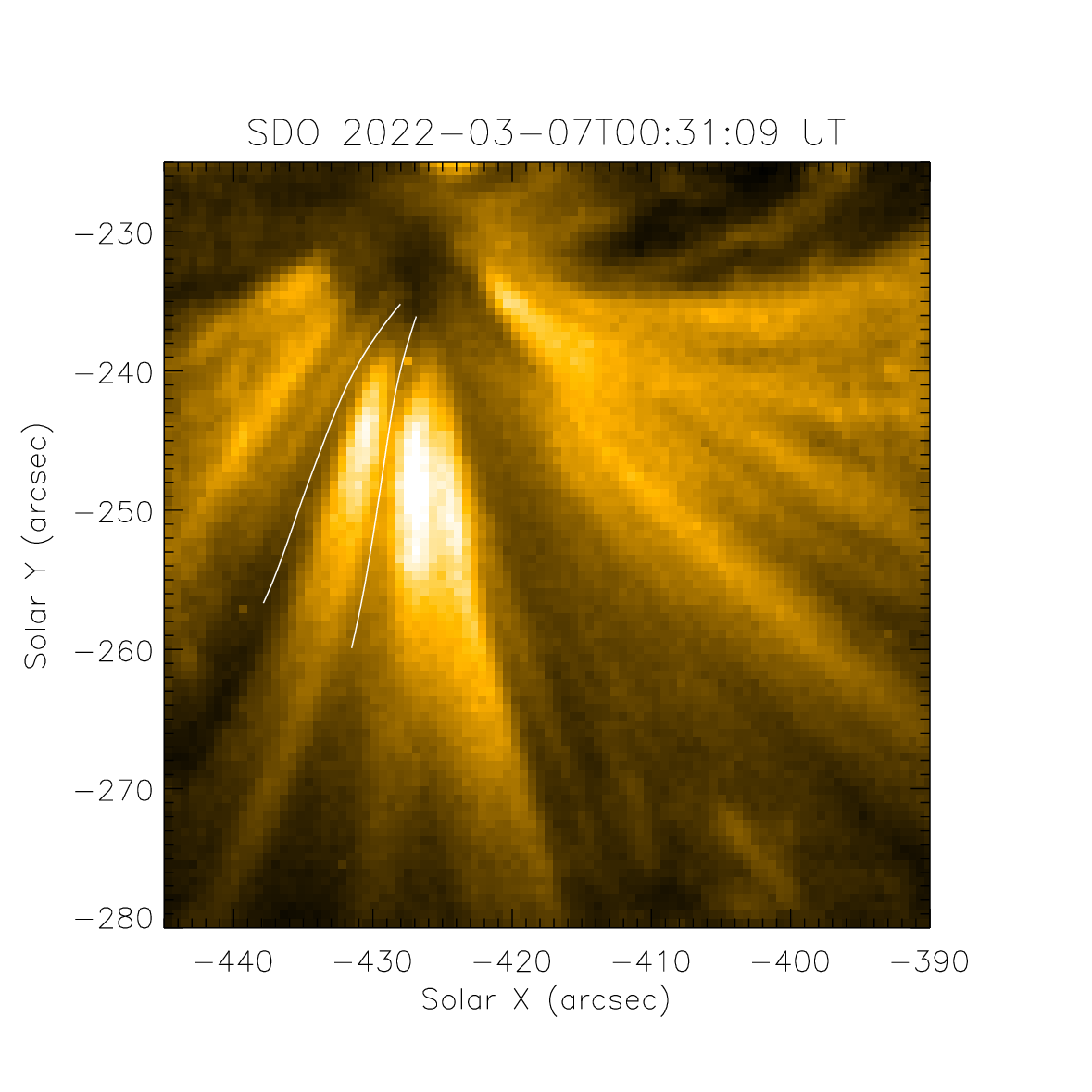}
    \end{minipage}
\setcounter{figure}{1}
\setcounter{subfigure}{2}
    \centering
    \begin{minipage}[b]{0.35\textwidth}
        \includegraphics[width=\linewidth, height=0.852626 \linewidth]{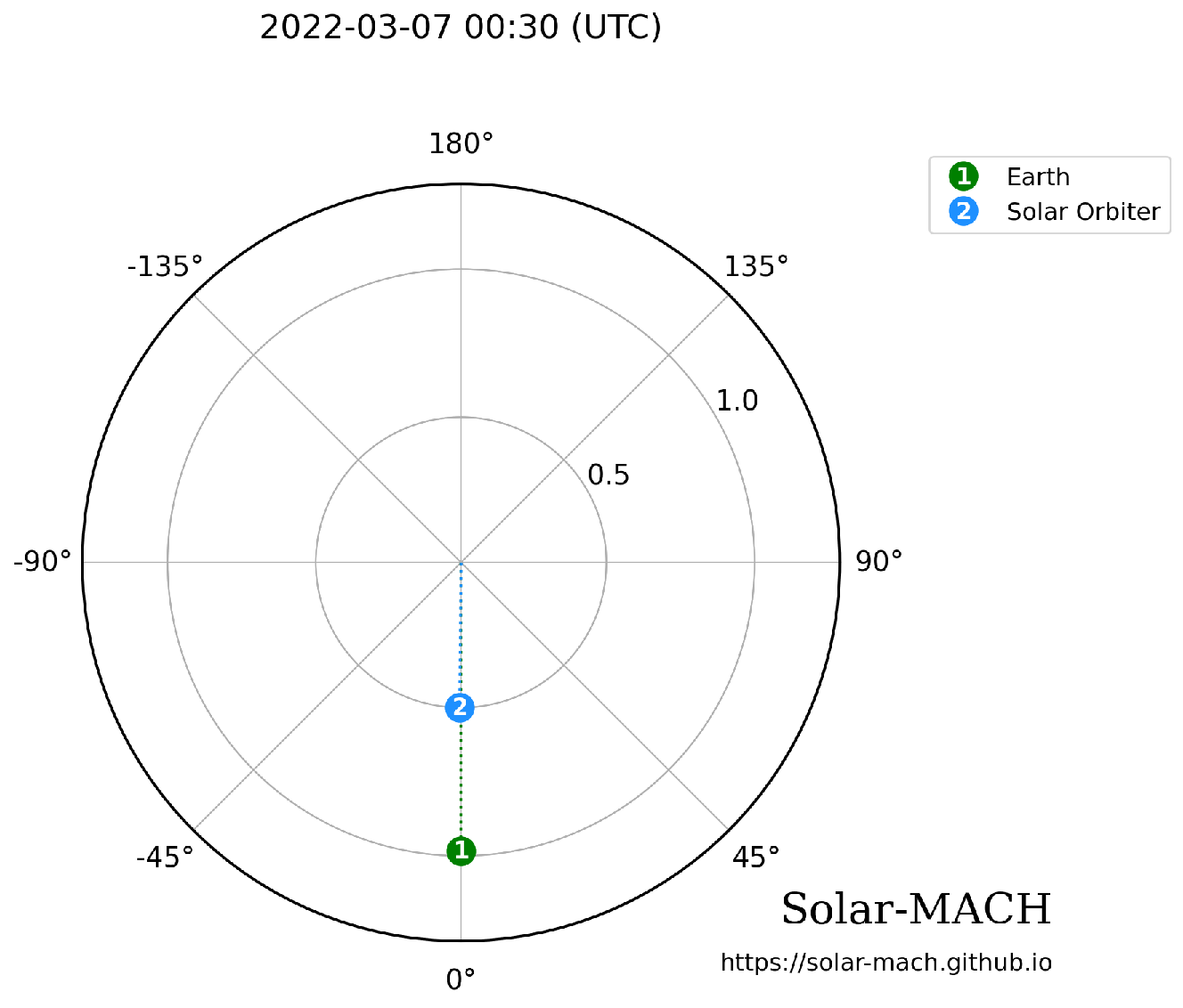}
    \end{minipage}  
\setcounter{figure}{1}
\setcounter{subfigure}{-1}
\caption{Sample coronal fan loop (loop 6b), outlined by the solid white curves, selected for constructing the time--distance map used in the subsequent analysis. \textbf{Left:} Observations from SolO/EUI-HRIEUV. \textbf{Middle:} Observations from SDO/AIA. \textbf{Right:} Heliocentric positions of Earth(SDO) and Solar Orbiter on 07 March 2022 at 00:30 UT, i.e., the time of observation of dataset 6, obtained using the Solar-MACH tool. The angular separation between the two observatories is approximately $3.0\si{\degree}$.}
\label{fig:loop}
\end{subfigure}


\subsection{Time-distance Map}
To construct the time-distance map, we compute the mean intensity across the loop. The distance coordinate represents successive pixels along the loop, with zero at the loop footpoint. The similar profiles for successive images are stacked together to create the time-distance map. The time-distance maps corresponding to loop 6b for both EUI and AIA are shown in Figure \ref{fig:xtmap}. To remove any slowly varying trend from these maps, we subtract a time-averaged signal from each row, built from the running average of the original signal with a window of about 10 $\mathrm{minutes}$, which ensures that the expected 3 $\mathrm{minute}$ period is not affected. Following this, we normalise the resultant intensities with the subtracted slowly varying trend to create final background-subtracted normalised time-distance maps, as shown in Figure \ref{fig:detrend}. To aid in further analysis, the errors on intensities within a time--distance map were calculated by considering contributions from both photon noise and readout noise (\citealt{Yuan_2012}; \citealt{Suraj_2025}).
For the SDO/AIA 171 Å channel, the readout noise and gain are 1.15 DN and 1.168 DN photon\(^{-1}\), respectively \citep{Boerner_2012}. For the Solar Orbiter/EUI-HRI EUV 174 Å channel, the corresponding values are 2.0 DN and 7.29 DN photon\(^{-1}\), respectively \citep{Gissot_2026}. These values are summarized in Table \ref{tab:noise}.

\begin{table}[htbp]
    \centering
    \caption{Readout noise and gain values for the instruments used in this study.}
    \vspace{0.3cm}
    {\renewcommand{\arraystretch}{1.5}
    \begin{tabular}{|c|c|c|}
        \hline
        \textbf{Instrument} & \textbf{Readout Noise (DN)} & \textbf{Gain (DN/photon)} \\
        \hline
        SDO/AIA 171~\AA & 1.15 & 1.168 \\
        \hline
        SolO/EUI-HRI EUV 174~\AA & 2.0 & 7.29 \\
        \hline
    \end{tabular}
    }
    \label{tab:noise}
\end{table}



\setcounter{figure}{2}
\setcounter{subfigure}{0}
\begin{subfigure}
\setcounter{figure}{2}
\setcounter{subfigure}{0}
    \centering
    \begin{minipage}[b]{\textwidth}
        \includegraphics[width=\linewidth, height= 0.3\linewidth]{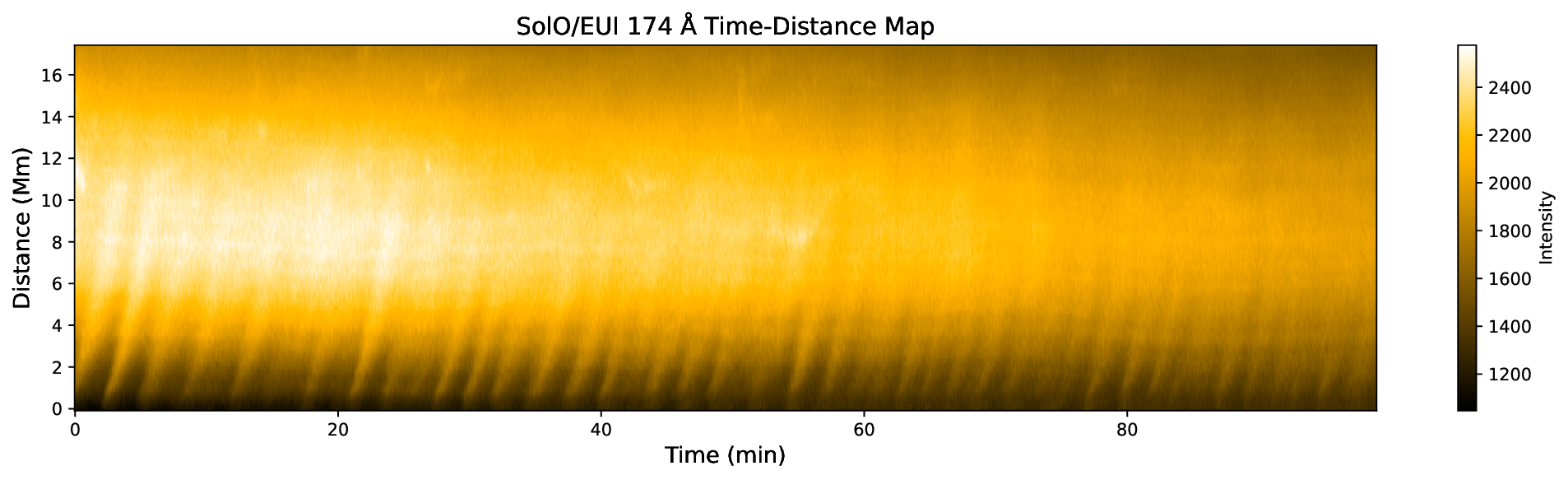}
    \end{minipage}  
   
\setcounter{figure}{2}
\setcounter{subfigure}{1}
    \begin{minipage}[b]{\textwidth}
        \includegraphics[width=\linewidth, height= 0.3\linewidth]{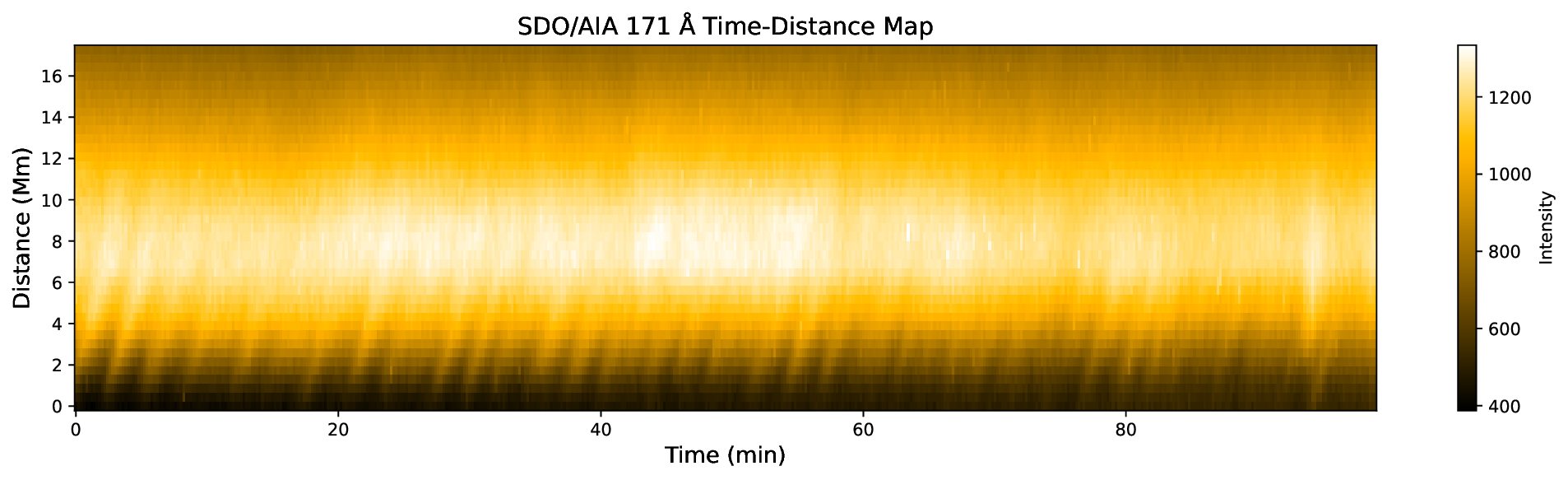}
    \end{minipage}

\setcounter{figure}{2}
\setcounter{subfigure}{-1}
\caption{Time-distance maps constructed from the intensity integrated across loop 6b, Figure~\ref{fig:loop}). The x-axis represents the elapsed time from the start of the observations (zero time), while the y-axis represents the distance measured from the loop footpoint (zero distance). Panels show observations from SolO/EUI-HRIEUV \textbf{(top)} and  SDO/AIA \textbf{(bottom)}.
}
\label{fig:xtmap}
\end{subfigure}


\setcounter{figure}{3}
\setcounter{subfigure}{0}
\begin{subfigure}
\setcounter{figure}{3}
\setcounter{subfigure}{0}
    \centering
    \begin{minipage}[b]{\textwidth}
        \includegraphics[width=\linewidth, height= 0.3\linewidth]{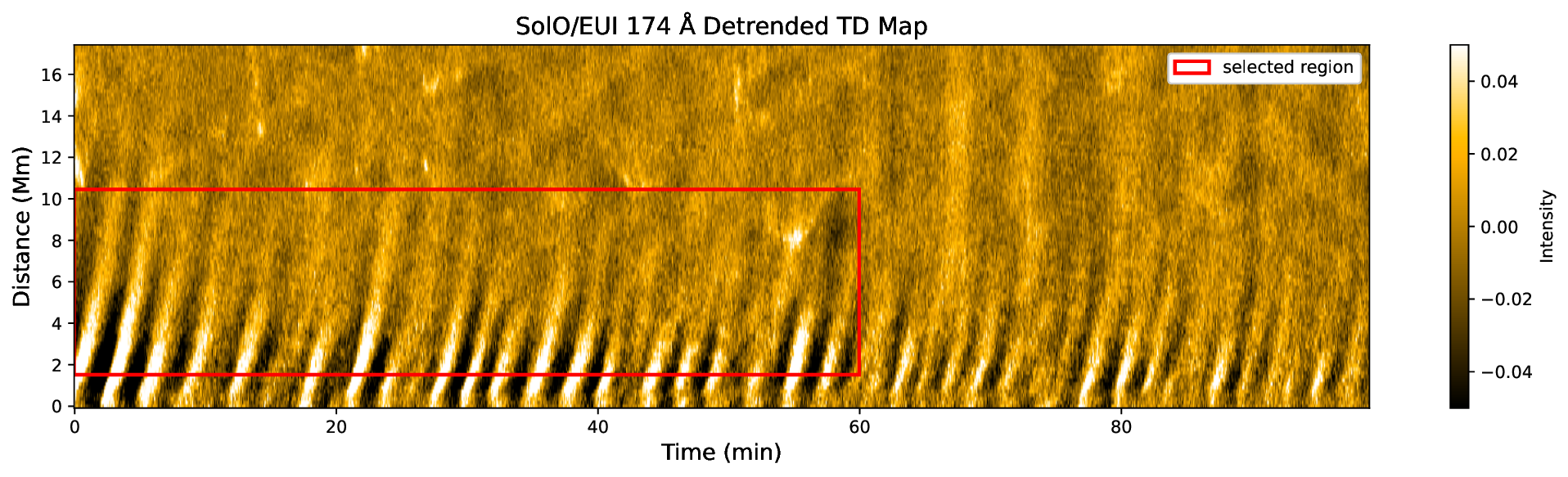}
    \end{minipage}  
   
\setcounter{figure}{3}
\setcounter{subfigure}{1}
    \begin{minipage}[b]{\textwidth}
        \includegraphics[width=\linewidth, height= 0.3\linewidth]{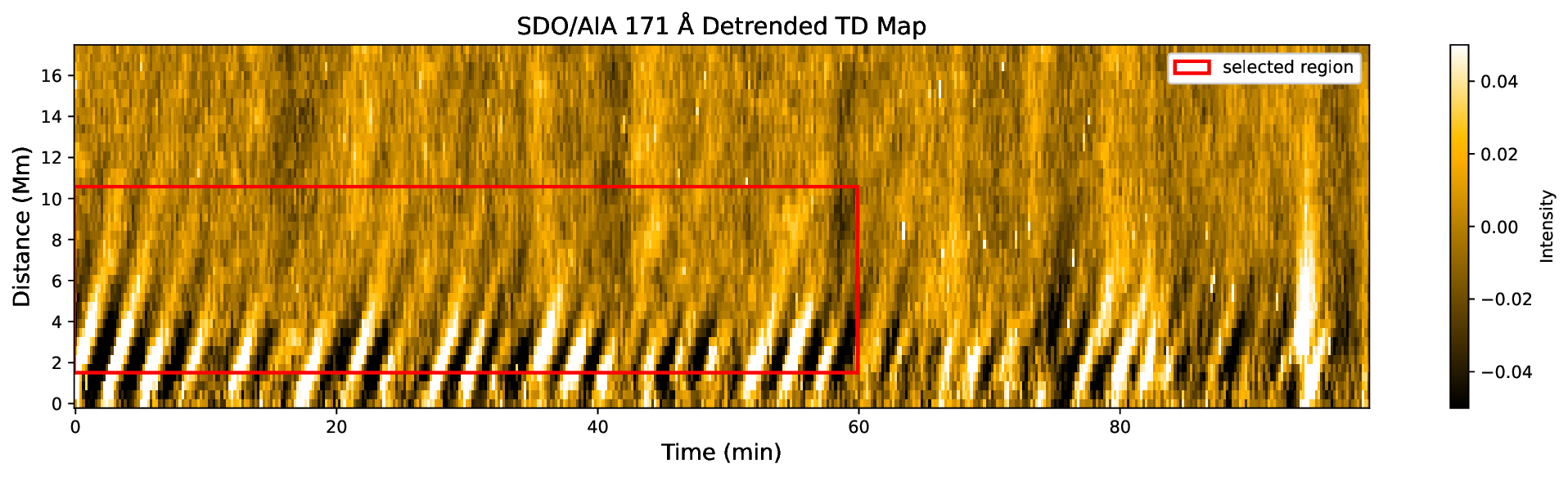}
    \end{minipage}

\setcounter{figure}{3}
\setcounter{subfigure}{-1}
\caption{The original time--distance maps presented in Figure~\ref{fig:xtmap} is detrended by smoothed running average signal with a window of 10 minute and normalised. The red rectangular box is the selected region within which we calculated the velocity, relative amplitude and damping length of slow waves. The  Panels shows normalised detrended time--distance maps observed from SolO/EUI-HRIEUV \textbf{(top)} and  SDO/AIA \textbf{(bottom)}.}
\label{fig:detrend}
\end{subfigure}


\subsection{Time Period and Velocity}
To determine the period of the slow wave, we will use a detrended time-distance map. First, we extracted the light curves at 5 consecutive distances from the location where the oscillation amplitude is maximum and produced the cumulative Fourier power spectra, from which the dominant frequency, $f_0$, is identified. The corresponding period is then estimated as $\frac{1}{f_0}$. To estimate the uncertainty, the uncertainty on $f_0$ was first estimated as the FWHM of the spectral peak, measured directly from the spectrum as the frequency interval over which the power exceeds half its peak value. This was then propagated to the period as $ \sigma_P = FWHM / f_0^2$. The Power spectral density of the light curves with respect to frequency derived from the detrended time-distance maps of loop 6b is shown in Figure \ref{fig:freq}. The dominant frequencies identified for loop 6b are 6.06$\pm$0.39 and 6.05$\pm$0.41 $\mathrm{mHz}$ in the EUI and AIA observations, respectively. This corresponds to a period of approximately 2.8$\pm$0.2 $\mathrm{minutes}$, same for both instruments. 



\setcounter{figure}{4}
\setcounter{subfigure}{0}
\begin{subfigure}
\setcounter{figure}{4}
\setcounter{subfigure}{0}
    \centering
    \begin{minipage}[b]{0.48\textwidth}
        \includegraphics[width=\linewidth]{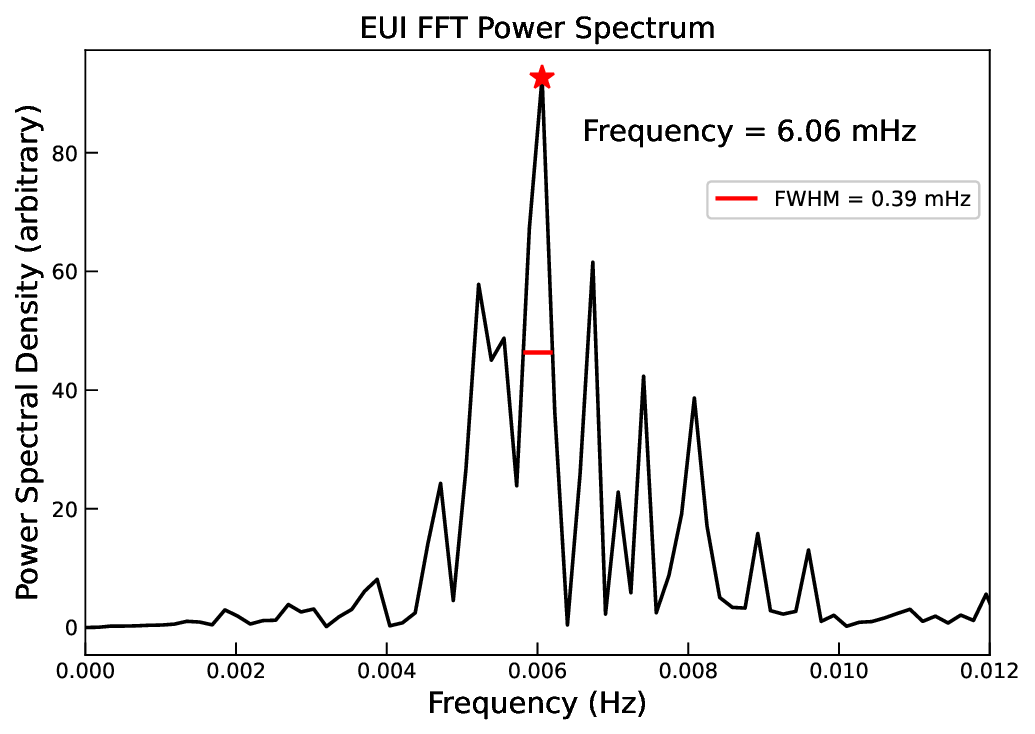}
    \end{minipage}  
\setcounter{figure}{4}
\setcounter{subfigure}{1}
    \begin{minipage}[b]{0.48\textwidth}
        \includegraphics[width=\linewidth]{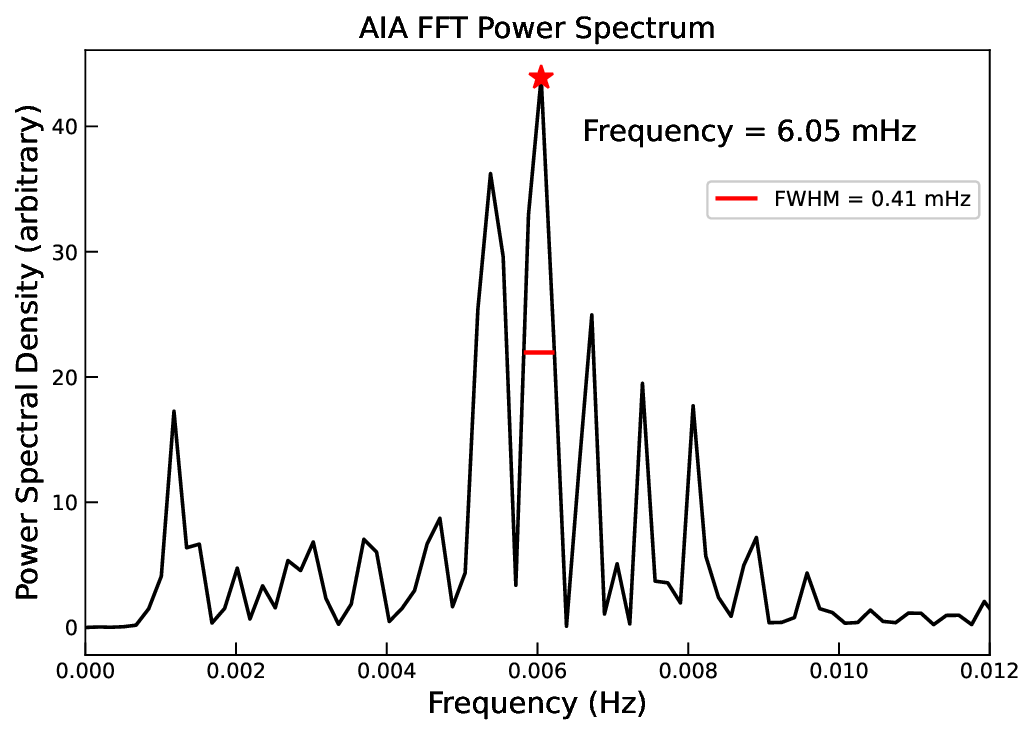}
    \end{minipage}

\setcounter{figure}{4}
\setcounter{subfigure}{-1}
\caption{Fourier power spectra derived from the detrended time--distance maps of loop 6b observed by SolO/EUI-HRIEUV \textbf{(left)} and  SDO/AIA \textbf{(right)}. The dominant oscillation frequency identified from the location of maximum power spectral density and the corresponding uncertainty estimated from the FWHM of the associated peak are listed in the plot.}
\label{fig:freq}
\end{subfigure}


The slope of the slanted ridges in the background-subtracted, normalized time--distance (TD) maps represent velocity at which the slow waves are propagating. To estimate this, the time lag at each spatial position was calculated using a cross-correlation technique with respect to the location with  maximum oscillation amplitude. The obtained time lags as a function of distance are then weighted by the corresponding peak cross correlation coefficient and fitted linearly to estimate the velocity. Because the amplitude of slow waves is known to be modulating over time \citep{2015ApJ...812L..15K,2020A&A...638A...6S} and rapidly decaying with distance, as also can be noted from the time-distance maps in Figure~\ref{fig:detrend}, we selected a region (marked by a red box in the figure) over which the oscillations display higher amplitude for a robust estimation of velocity. The bottom boundary of this region is selected as the location with maximum oscillation amplitude in AIA while the other boundaries are chosen based on the visibility of oscillations with good contrast. The same region is chosen from the corresponding EUI map for proper comparison. Similar methods have been earlier adopted to avoid accumulation of uncertainties due to low-amplitude noisy regions in the time-distance maps \citep[e.g.,][]{rebecca_2026}. Moreover, the selected spatial and temporal extents for all the loops in our sample are given in Table~\ref{tab:slit} in Appendix. The estimated time lags and the corresponding linear fits from both EUI and AIA data for the case of loop 6b, are shown in Figure~\ref{fig:Velocity}. The velocities calculated from these fits are $49.5 \pm 0.7$ and  $41.5 \pm 1.1$ $\mathrm{km\,s^{-1}}$ for the case of EUI and AIA, respectively. The errors in the values correspond to the uncertainties in the slope obtained from the linear fit. 


\setcounter{figure}{5}
\setcounter{subfigure}{0}
\begin{subfigure}
\setcounter{figure}{5}
\setcounter{subfigure}{0}
    \centering
    \begin{minipage}[b]{0.48\textwidth}
        \includegraphics[width=\linewidth]{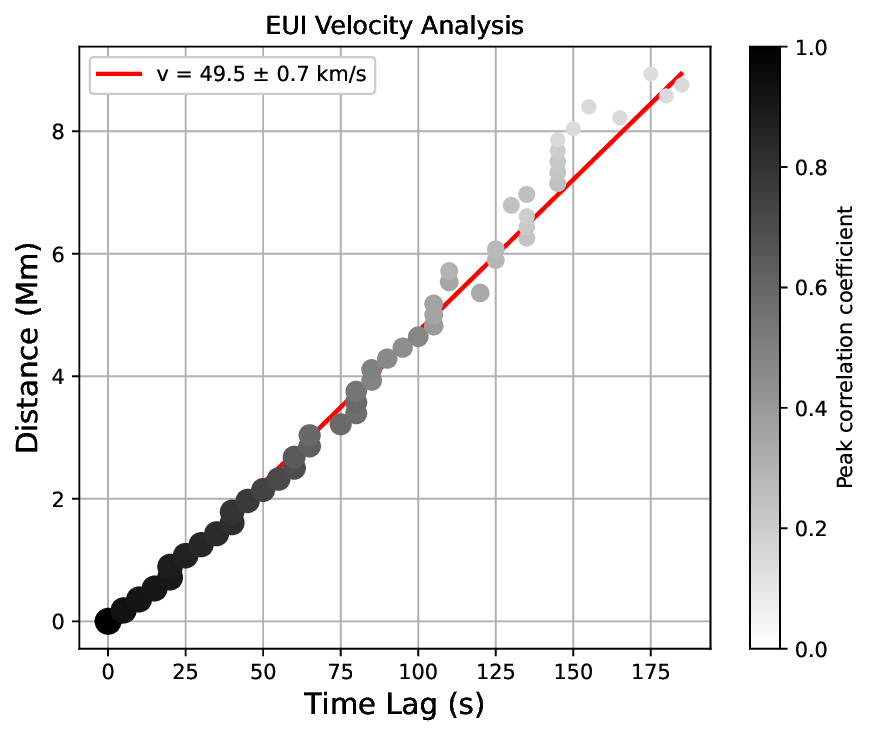}

    \end{minipage}  
\setcounter{figure}{5}
\setcounter{subfigure}{1}
    \begin{minipage}[b]{0.48\textwidth}
        \includegraphics[width=\linewidth]{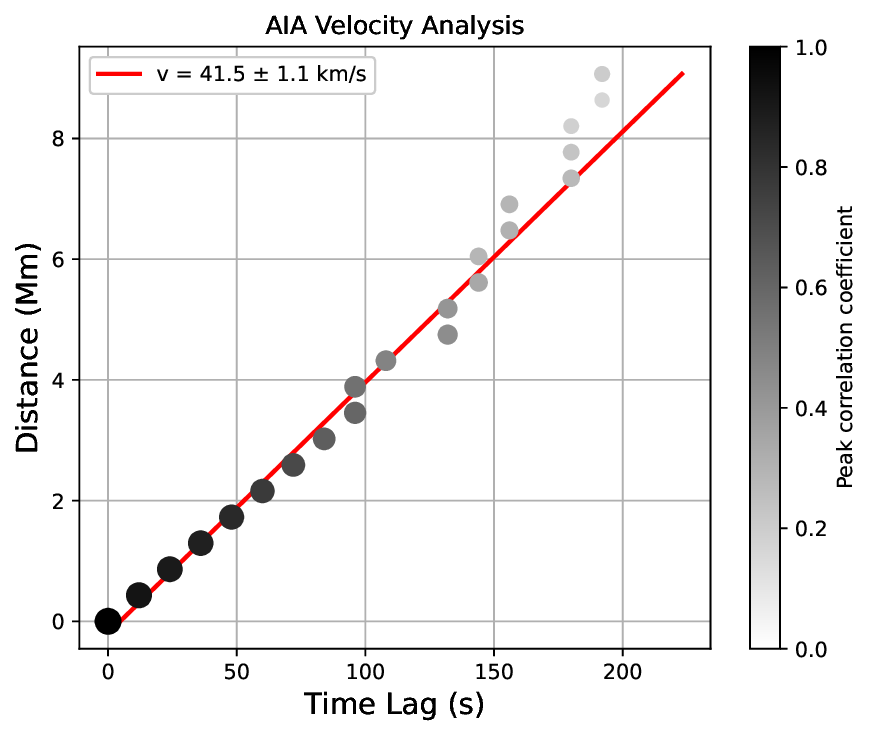}

    \end{minipage}

\setcounter{figure}{5}
\setcounter{subfigure}{-1}
\caption{Time lags obtained from cross-correlation analysis of intensities at each spatial position in the detrended time--distance maps corresponding to loop 6b, derived from SolO/EUI-HRIEUV \textbf{(left)} and  SDO/AIA \textbf{(right)} observations. The solid red line represents a linear fit  to the measured time lags weighted by the corresponding peak cross correlation coefficient. The slope of the linear fit gives the projected propagation speed of the slow magnetoacoustic wave, listed in the plots.
}
\label{fig:Velocity}
\end{subfigure}

\subsection{ Relative Amplitude and Damping Length}
As mentioned earlier, the slow waves exhibit rapid decay as they propagate along the coronal loops. Different methods have been adopted in the past to estimate a characteristic scale to quantify the damping of slow waves. Here, we employ the amplitude tracking method \citep{2019_krishna}, since it represents average behavior of amplitudes across a selected duration. In this method, the amplitude of the oscillation, A, at each spatial position is directly measured by the the standard deviation, $\sigma$ of the signal, by the relation $A = \sqrt{2} \sigma$, assuming that the oscillation is a purely sinusoidal signal. We then normalised the amplitude with the background (time-averaged intensities from the original time series) to obtain the relative amplitude as a function of distance along the loop. These data were fit with the decaying exponential function of the form 
\begin{equation}
    \textbf{$A(x) = A_0  e^{\frac{-x}{L_d}} + C $},
\end{equation}
where x is the distance along the loop, $L_d$ is the damping length, and $ C$ is a constant. $A_0 $ represents the maximum relative amplitude. The damping length analysis for loop 6b is shown in the Figure \ref{fig:damp}, where the amplitudes at each distance are shown by blue circles and the fitted exponential decay to get the damping length is shown by the magenta line. The vertical error bars represent the uncertainty in the amplitude at each position, estimated as the median of the errors at that position in the time--distance map. The obtained values of amplitude and damping length from the fit are $6.2 \pm 0.1$\% and $1.93 \pm 0.19$ $\mathrm{Mm}$ for EUI and $7.7 \pm 0.3$\% and $1.80 \pm 0.45 $  $\mathrm{Mm}$ for AIA respectively. The quoted uncertainties in the parameters correspond to fitting errors. 


\setcounter{figure}{6}
\setcounter{subfigure}{0}
\begin{subfigure}
\setcounter{figure}{6}
\setcounter{subfigure}{0}
    \centering
    \begin{minipage}[b]{0.48\textwidth}
        \includegraphics[width=\linewidth]{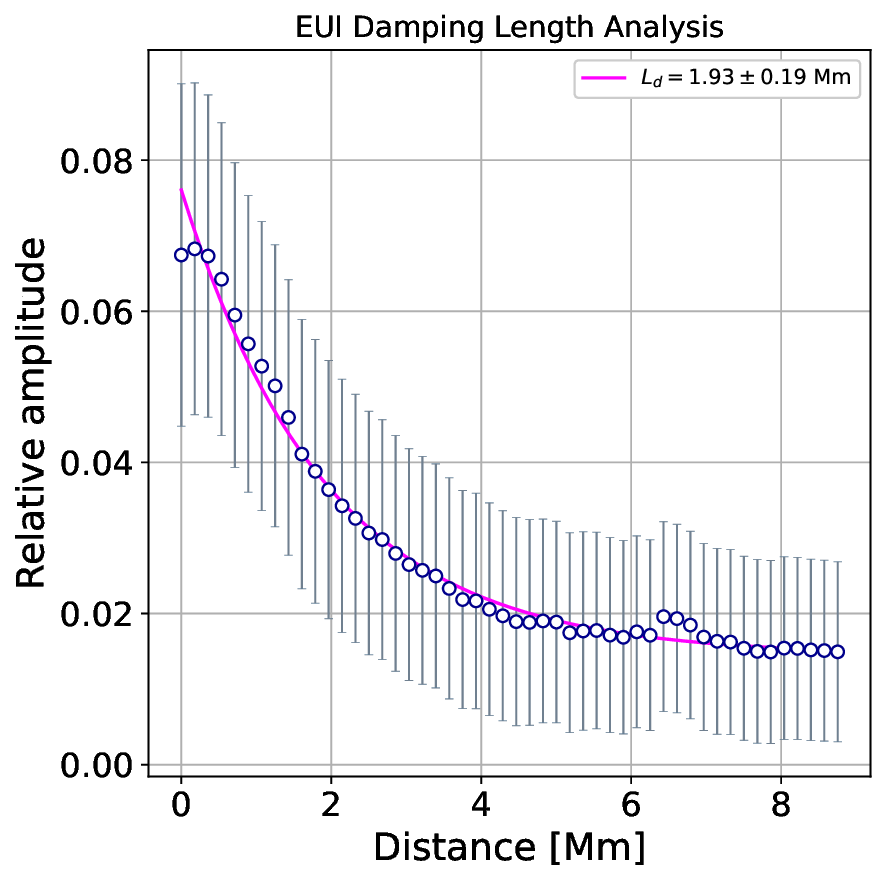}

    \end{minipage}  
\setcounter{figure}{6}
\setcounter{subfigure}{1}
    \begin{minipage}[b]{0.48\textwidth}
        \includegraphics[width=\linewidth]{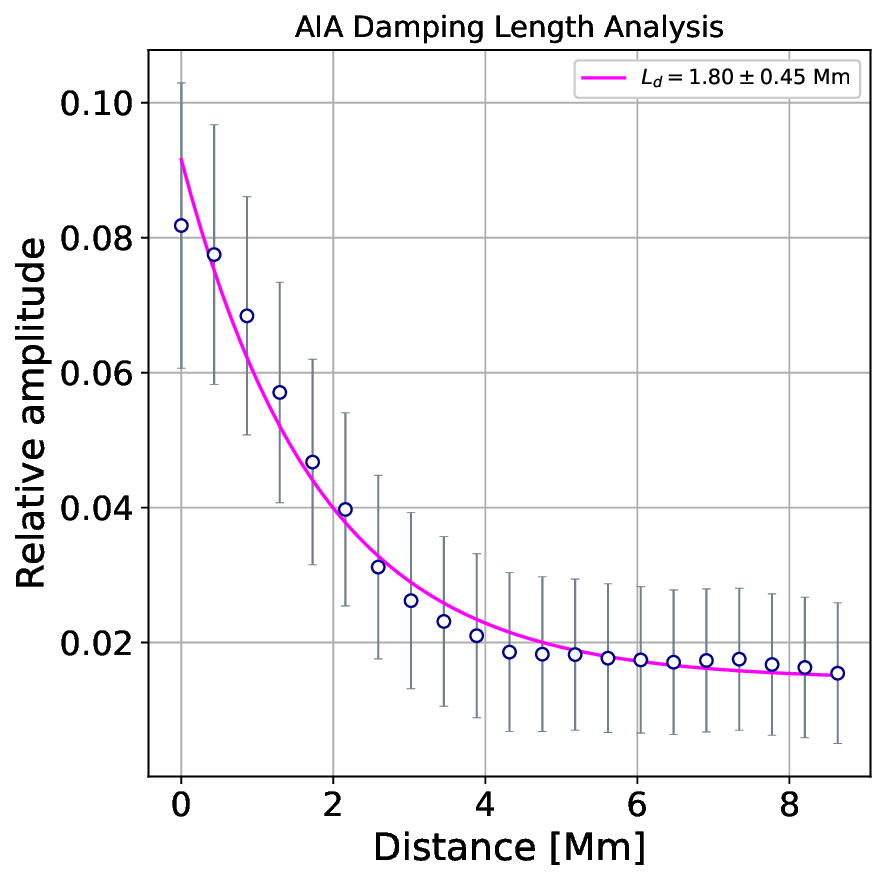}

    \end{minipage}

\setcounter{figure}{6}
\setcounter{subfigure}{-1}
\caption{Relative wave amplitude as a function of distance along loop 6b, derived from the detrended time--distance maps. The magenta curve represents the best-fit exponentially damped function, from which the damping length is determined (by amplitude-tracing method). Panels show observations from SolO/EUI-HRIEUV \textbf{(left)} and  SDO/AIA \textbf{(right)}.
}
\label{fig:damp}
\end{subfigure}



\section{Results and Conclusions} \label{result}
We perform a statistical study of the damping length and other properties of slow waves observed simultaneously from two different instruments with almost parallel lines of sight. We explore all the available data from SOlO/EUI-HRIEUV that meet our selection criteria and identify 20 sunspot-rooted open fan loops that display clear and persistent oscillations. The measured parameters include, the time-period of the slow wave ranging between 2.6 to 4.0 $\mathrm{minutes}$, the projected velocities ranging from 31 to 78 $\mathrm{km\,s}^{-1}$, and the projected damping lengths ranging from 0.7 to 4.8 $\mathrm{Mm}$, as observed by both instruments. The individual ranges of the oscillation parameters obtained using SolO/EUI and SDO/AIA data are listed in Table~\ref{tab:range} while the extracted values for each loop are listed in Table \ref{tab:result} in the appendix. For comparison, the Table~\ref{tab:range} also includes the parameter ranges across 63 oscillation events observed in the footpoints of large coronal loops using TRACE observations, as reported by \citep{McEwan_2006,2002_DeMoortel}. Considering the congruency of the sample, the ranges of parameters obtained from EUI and AIA are pretty consistent with each other. A detailed comparison with the TRACE results is not a goal of this study, but it is important to note that the characteristic length reported in the TRACE observations corresponds to a detection length estimated using a different method, rather than a damping length derived from an exponential fit here. Furthermore, in literature, one may see that a characteristic damping scale is estimated differently by different authors. Although we note that the exact value may be sensitive to the adopted method, employing a single method (amplitude tracking method) across both instruments here allows us to make a fair comparison.

\begin{figure*}[h]
    \centering
    \includegraphics[width=\textwidth]{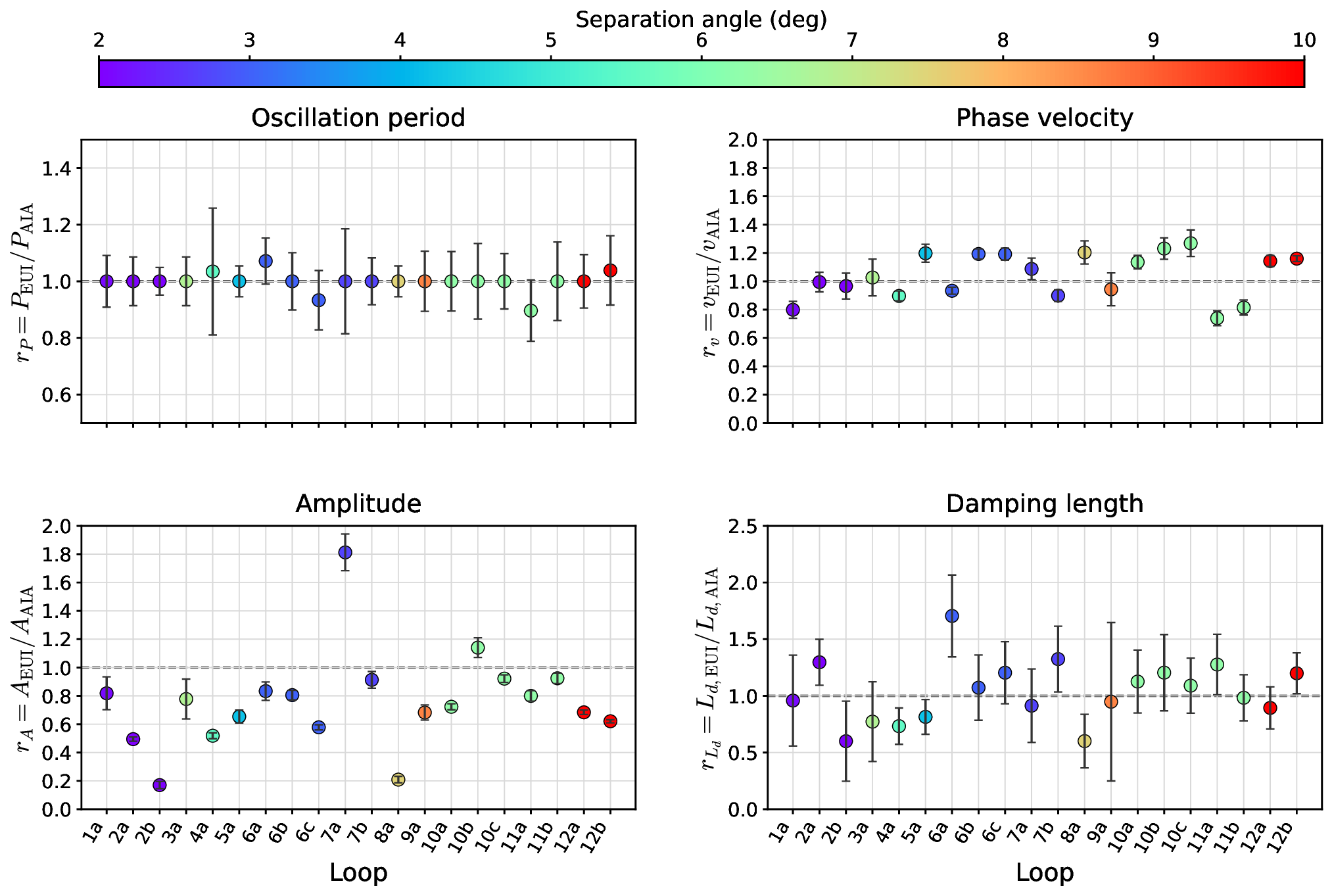}
    \caption{
    Comparison of the ratios of oscillation parameters of all the loops observed from EUI and AIA. The top-left, top-right, bottom-left, and bottom-right panels show the period ratio, velocity ratio, amplitude ratio, and damping-length ratio, respectively. Error bars indicate the uncertainties in the derived quantities. The colour scale indicates the separation angle between the two instruments at the time of observation.}
    \label{fig:ratio_comparison}
\end{figure*}

Additionally, we plotted the ratio of all oscillation parameters of the slow waves for all the loops observed from EUI and AIA in Figure \ref{fig:ratio_comparison}. The top-left, top-right, bottom-left, and bottom-right panels show the period ratio, velocity ratio, amplitude ratio, and damping-length ratio, respectively. Error bars indicate the propagated uncertainties in the derived quantities. The colour scale denotes the separation angle between both instruments at the time of observation.
The ratios of the parameters measured using EUI and AIA were calculated as

\begin{equation}
    r_X = \frac{X_{\mathrm{EUI}}}{X_{\mathrm{AIA}}},
\end{equation}

where \(X\) represents the oscillation period, amplitude, phase velocity, or damping length. Considering independent uncertainties in the two measurements, the uncertainty in each ratio, $\sigma_{r_X}$, was calculated using standard error propagation as

\begin{equation}
\sigma_{r_X} = r_X
\sqrt{
\left(\frac{\sigma_{X,\mathrm{EUI}}}{X_{\mathrm{EUI}}}\right)^2
+
\left(\frac{\sigma_{X,\mathrm{AIA}}}{X_{\mathrm{AIA}}}\right)^2
}.
\label{eq:err_prop}
\end{equation}

Here, $(\sigma_{X,\mathrm{EUI}})$ and $(\sigma_{X,\mathrm{AIA}})$ denote the uncertainties associated with the EUI and AIA measurements, respectively.

As may be seen, the ratio of time periods obtained for all the loops is very close to one, i.e., the time period is observed to be nearly the same in both instruments. The velocity values are not as similar but the ratio of velocities measured from EUI and AIA is also constrained close to 1.0.
In comparison, the damping length ratio is slightly less constrained but still scattered around a value of 1.0 and has larger uncertainties. Note that the differences in the instrumental characteristics of SDO/AIA and SolO/EUI-HRIEUV, including their response functions, pixel scales, and noise levels, may introduce systematic differences in the measured damping lengths. Such instrumental effects could contribute to the observed scatter in the velocity and damping-length ratio. In contrast to the other parameters, the amplitude ratio appears quite skewed with bulk of the values lower than 1, suggesting consistently lower amplitudes observed by EUI. The exact reason for this behavior is not immediately clear and requires further investigation. However, we note a similar report by \citet{2022_Zhong}, who observed lower oscillation amplitudes in EUI, as compared to that in AIA, although instead of longitudinal oscillations, the transverse (decayless kink) oscillations were investigated in their study.

Further, to determine if the damping lengths measured from both instruments are statistically different, we performed a paired \(t\)-test, which showed no significant difference between the values. For our sample size of 20 loops (19 degrees of freedom) with a mean difference in damping length of 0.11 Mm, the test statistic, $t$ is estimated to be $t(19) = -0.71$, the magnitude of which is much lower than the critical value, $t_{\mathrm{crit}} (=2.09)$ at the 5\% level. The corresponding 95\% confidence interval is at [-0.44,\,0.22] Mm. Additionally, a $p-$value of 0.49 is obtained, which is much higher than the 5\% (0.05) significance level. These results suggest that the observed difference in damping lengths measured by two instruments is not statistically significant. Therefore, the obtained damping lengths from AIA and EUI can be considered as consistent with each other. One may also note that the cases where the damping length ratio exhibits large deviation from 1.0 do not necessarily correspond to a large separation angle between the instruments (loop 2b \& 6a, for e.g.). To further examine the dependence of damping length ratio on separation angle, we conducted Pearson and Spearman rank correlation tests. The Pearson test gave a correlation coefficient, $r = -0.18$, and a $p-$ value of 0.43. The Spearman rank test gave a correlation coefficient, $\rho= -0.18$, and a $p-$ value of 0.44. The near-zero correlation coefficients and high statistical significance (indicated by $p-$ values) imply that there is no meaningful relationship between the measured damping length ratios and the separation angle between the instruments in our sample.

\begin{figure*}[h]
    \centering
    \includegraphics[width=0.7\textwidth]{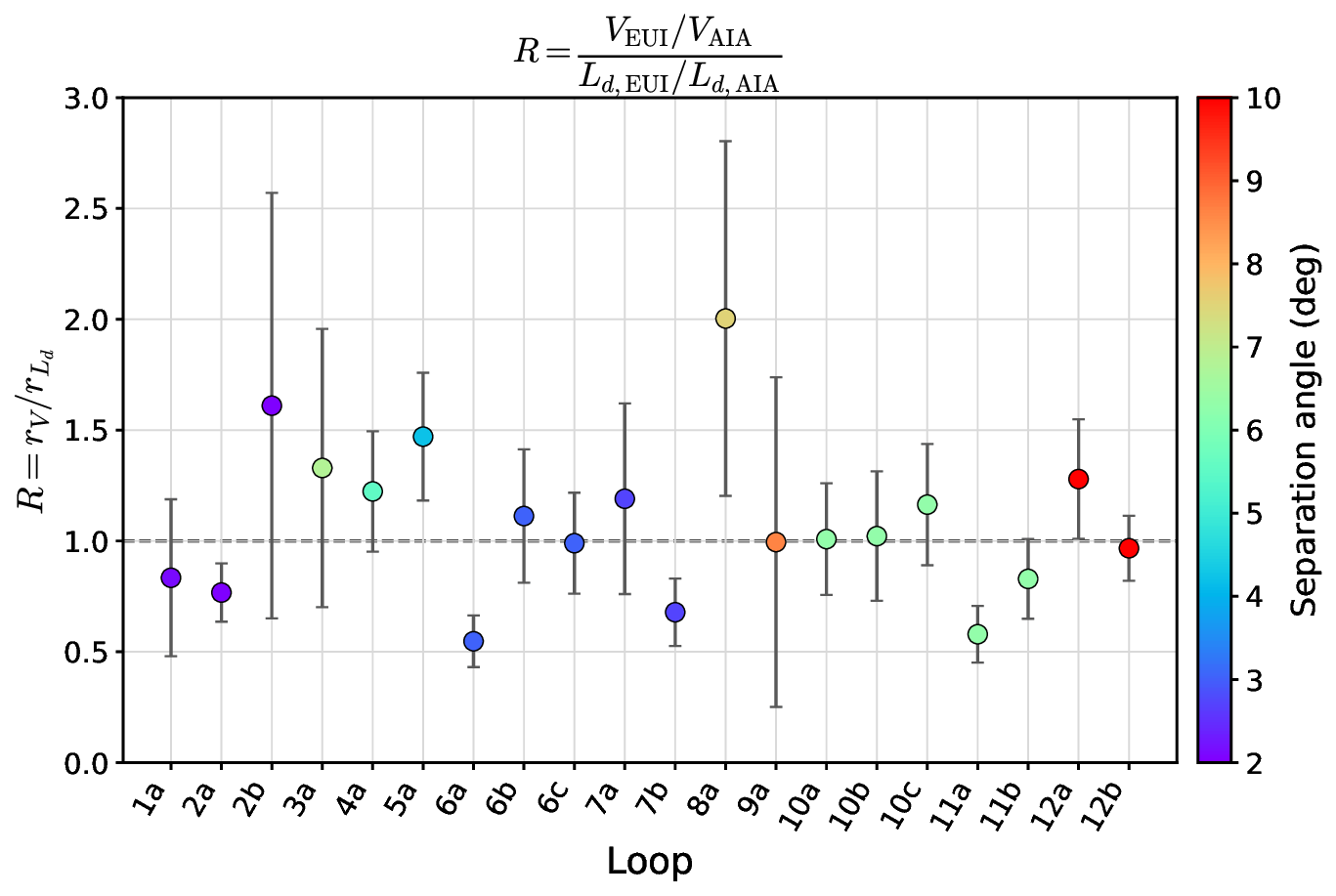}
    \caption{ The ratio, $R$, of velocity ratio, $r_V$, and damping length ratio, $r_{L_d}$, for all the loops with error bars indicating the propagated uncertainties in the derived quantities. The colour scale indicates the separation angle between the two instruments at the time of observation.
    }
    \label{fig:v_dl_ratio}
\end{figure*}

Following \citep{rebecca_2026}, to isolate any effect of viewing angle, we also plot the ratio of velocity and damping length ratios, $R$, for all loops in Figure \ref{fig:v_dl_ratio}. The value of $R$ is estimated as

\begin{equation}
R = \frac{V_{\mathrm{EUI}}/V_{\mathrm{AIA}}}
         {L_{d,\mathrm{EUI}}/L_{d,\mathrm{AIA}}}
  = \frac{r_V}{r_{L_d}}.
\end{equation}

Here $r_V$ and $r_{L_d}$, represent the ratios of velocity and damping length respectively, estimated from EUI to AIA. While the effect of any difference in viewing angle from EUI and AIA is still remained in ratios, $r_V$ and $r_{L_d}$, because the measurement of velocity and damping length involve the same projected distances, the ratio $R$, would be devoid of this effect. Consequently, if the observed variations in the ratios of velocity and damping length across different loop structures is purely because of minor differences in viewing angles of EUI and AIA, this should be eliminated in the ratio $R$, resulting in a value near unity. As may be seen from Figure \ref{fig:v_dl_ratio}, the $R$ value for bulk of the loops in our sample is close to 1.0. Some loops still display large deviations (e.g., loops 2b, 6a, and 8a), even at smaller separation angles between the spacecrafts (e.g., loop 6a), suggesting that additional instrumental effects, as discussed before, could also be in play. Note that the uncertainties on parameter $R$, represented by error bars in Figure~\ref{fig:v_dl_ratio} are estimated following error propagation method (Equation~\ref{eq:err_prop}).

\begin{table}[h]
    \centering
    \caption{Range of parameters of slow waves observed by SolO/EUI-HRIEUV,
    SDO/AIA, and TRACE (taken from \citep{McEwan_2006,2002_DeMoortel}).}
    \label{tab:range}

    \vspace{0.3cm}

    {\renewcommand{\arraystretch}{1.5}
    \begin{tabular}{|
        >{\centering\arraybackslash}p{5.5cm}|
        >{\centering\arraybackslash}p{3cm}|
        >{\centering\arraybackslash}p{3cm}|
        >{\centering\arraybackslash}p{3cm}|}

    \hline
    \multirow{2}{*}{Parameter} & \multicolumn{3}{c|}{Range} \\
    \cline{2-4}
    & EUI & AIA & TRACE \\
    \hline
    Oscillation Period ($\mathrm{min}$)
    & 2.6--4.0 & 2.6--4.0 & 2.4--9.2 \\
    \hline
    Propagation Speed ($\mathrm{km\,s^{-1}}$)
    & 31.8--78.1 & 37.4--76.2 & 45--205 \\
    \hline
    Relative Amplitude (\%)
    & 0.7--10.6 & 0.9--15.5 & 0.7--14.6 \\
    \hline
    Damping Length/ Detection Length ($\mathrm{Mm}$)
    & 0.73--4.81 & 0.77--3.71 & 2.9--23.2$^{*}$ \\
    \hline
    \end{tabular}
    }
\vspace{0.5cm}
\begin{minipage}{\textwidth}
$^{*}$ TRACE values correspond to detection length instead of damping length
\end{minipage}
\end{table}


Overall, in summary, we find that the oscillation periods, projected propagation speeds, and projected damping lengths measured from EUI and AIA are generally consistent with each other, especially when the spacecrafts' lines of sight are nearly aligned ($<10 \si{\degree}$ separation angle), as considered in our sample. In particular, the projected damping lengths derived from the two instruments show good agreement, implying that the apparent instrument dependence of this parameter observed earlier by \cite{meadowcroft_2024} is perhaps an effect of the difference in the viewing angle of the instruments. However, large deviations in the parameters observed in our sample, albeit in a minority of cases, point to the possibility of additional instrumental effects and necessitate further investigation.

Future works may focus on extending our study to a larger sample to strengthen the statistical significance of the derived wave parameters and their comparison. Additionally, the obtained oscillation parameters can be utilised for seismological applications. For instance, one could infer the loop temperature by assuming that the measured propagation speed of the slow waves is comparable to the local sound speed. Although, this requires knowledge of the true propagation speed (after correcting for projection effects), one could obtain this information from cotemporal observations from EUI and AIA with larger separation angle between the two instruments, where a triangulation method can be used to determine the projection angle and, consequently, the true propagation speed and the true damping length. Such observations would also allow for a more detailed investigation of line-of-sight effects on damping length measurements. Furthermore, the true propagation speed, together with plasma parameters such as temperature and density obtained from differential emission measure (DEM) analysis, would enable a study of the damping mechanisms, the estimation of transport coefficients, and a comparison of the observed damping lengths with theoretical predictions.

\section*{Author Contributions}
SK carried out the complete data analysis and prepared the initial manuscript. SKP designed the project and contributed to the review and editing of the manuscript. SKT assisted in selecting the appropriate datasets. All this work was carried out under the co-supervision of MVSK.

\section*{Funding}
SK gratefully acknowledges the financial support provided by the Council of Scientific \& Industrial Research (CSIR), Government of India, under the research scheme Junior Research Fellowship (JRF), \textbf{CSIR File No.} $09/0948(19657)/2024-EMR-I$. SKP is grateful to ISRO for a RESPOND grant (No. ISRO/RES/2/453/25-26) and to the Royal Society for the International Exchanges grant (No. IES/R3/243262).

\section*{Acknowledgments}
SK sincerely thanks Upasna Baweja for insightful discussions and valuable feedback on this work. The AIA data used in this study are courtesy of NASA's Solar Dynamics Observatory (SDO) and the AIA consortium. The EUI data are courtesy of the ESA/NASA Solar Orbiter mission and the EUI consortium.

\section*{Data Availability Statement}
All the AIA and EUI data used in this work are publicly available on Joint Science Operations Center (JSOC) database and Solar Orbiter Archive, respectively.

\bibliographystyle{Frontiers-Harvard} 

\FloatBarrier

\bibliography{references}



\appendix

\section{Appendix}
The extracted slow-wave parameters measured for all analysed loops are listed in Table \ref{tab:result}. The ratios presented in Figure~\ref{fig:ratio_comparison} are calculated from these values.

Additional information on our analysis including the helioprojective coordinates of the base of the selected loops, chosen spatial and temporal ranges for the estimation of velocity, oscillation amplitude, and damping length are listed in Table \ref{tab:slit}. Note that the spatial range begins from the base of our slit and the temporal range begins from the start time of the observations.


\begin{table}[h]
    \centering
        \caption{Loop numbers are assigned based on the dataset number with suffixes 'a', 'b', and 'c', used to distinguish the different loops within a dataset. The time period, relative amplitude, velocity, and damping length of slow waves, extracted from EUI/SolO and AIA/SDO data are listed for all the selected 20 loops in our sample.}
        \vspace{0.3cm}
    {\renewcommand{\arraystretch}{1.1}
    \hspace*{-1.5cm}
    \begin{tabular}{|
        >{\centering\arraybackslash}p{1.0cm}|
        >{\centering\arraybackslash}p{1.2cm}|
        >{\centering\arraybackslash}p{1.2cm}|
        >{\centering\arraybackslash}p{1.7cm}|
        >{\centering\arraybackslash}p{1.7cm}|
        >{\centering\arraybackslash}p{2.0cm}|
        >{\centering\arraybackslash}p{2.0cm}|
        >{\centering\arraybackslash}p{2.3cm}|
        >{\centering\arraybackslash}p{2.3cm}|
        }

\hline Loop No. & \multicolumn{2}{|c|}{Time Period ($\mathrm{min}$)} & \multicolumn{2}{|c|}{Relative Amplitude (\%)} & \multicolumn{2}{|c|}{Velocity ($\mathrm{km\,s^{-1}}$)} & \multicolumn{2}{|c|}{Damping Length ($\mathrm{Mm}$)} \\
\hline  & EUI & AIA & EUI & AIA & EUI & AIA & EUI & AIA \\

\hline 1a & $3.1\pm0.2$ & $3.1\pm0.2$ & $2.7\pm0.2$ & $3.3\pm0.4$ & $31.8\pm1.3$ & $39.8\pm2.5$ & $2.52\pm0.53$ & $2.63\pm0.95$ \\
\hline 2a & $2.6\pm0.2$ & $2.6\pm0.1$ & $4.6\pm0.1$ & $9.3\pm0.2$ & $55.3\pm3.3$ & $55.6\pm2.0$ & $4.81\pm0.44$ & $3.71\pm0.47$ \\
\hline 2b & $2.9\pm0.1$ & $2.9\pm0.1$ & $0.8\pm0.1$ & $4.7\pm0.4$ & $40.0\pm1.7$ & $41.4\pm3.5$ & $1.53\pm0.79$ & $2.55\pm0.72$ \\
\hline 3a & $2.6\pm0.1$ & $2.6\pm0.2$ & $0.7\pm0.1$ & $0.9\pm0.1$ & $38.4\pm1.1$ & $37.4\pm4.6$ & $1.29\pm0.35$ & $1.67\pm0.61$ \\
\hline 4a & $3.0\pm0.5$ & $2.9\pm0.4$ & $2.8\pm0.1$ & $5.4\pm0.1$ & $36.4\pm0.8$ & $40.6\pm1.3$ & $1.92\pm0.24$ & $2.62\pm0.47$ \\
\hline 5a & $2.6\pm0.1$ & $2.6\pm0.1$ & $1.7\pm0.1$ & $2.6\pm0.1$ & $78.1\pm1.8$ & $65.2\pm3.1$ & $2.81\pm0.27$ & $3.45\pm0.56$ \\
\hline 6a & $3.0\pm0.2$ & $2.8\pm0.1$ & $2.5\pm0.1$ & $3.0\pm0.2$ & $54.7\pm0.8$ & $58.6\pm1.3$ & $4.16\pm0.22$ & $2.44\pm0.50$ \\
\hline 6b & $2.8\pm0.2$ & $2.8\pm0.2$ & $6.2\pm0.1$ & $7.7\pm0.3$ & $49.5\pm0.7$ & $41.5\pm1.1$ & $1.93\pm0.19$ & $1.80\pm0.45$ \\
\hline 6c & $2.8\pm0.3$ & $3.0\pm0.1$ & $3.7\pm0.1$ & $6.4\pm0.1$ & $55.9\pm0.9$ & $46.9\pm1.5$ & $2.95\pm0.36$ & $2.45\pm0.47$ \\
\hline 7a & $2.7\pm0.4$ & $2.7\pm0.3$ & $2.9\pm0.1$ & $1.6\pm0.1$ & $52.3\pm2.2$ & $48.1\pm2.7$ & $2.11\pm0.30$ & $2.31\pm0.75$ \\
\hline 7b & $2.7\pm0.1$ & $2.7\pm0.2$ & $2.1\pm0.1$ & $2.3\pm0.1$ & $38.1\pm1.1$ & $42.4\pm1.5$ & $4.00\pm0.37$ & $3.02\pm0.60$ \\
\hline 8a & $2.6\pm0.1$ & $2.6\pm0.1$ & $1.9\pm0.2$ & $9.1\pm0.3$ & $65.6\pm3.3$ & $54.5\pm2.5$ & $1.49\pm0.50$ & $2.48\pm0.51$ \\
\hline 9a & $4.0\pm0.3$ & $4.0\pm0.3$ & $5.8\pm0.3$ & $8.5\pm0.5$ & $36.6\pm3.7$ & $38.8\pm2.7$ & $0.73\pm0.34$ & $0.77\pm0.44$ \\
\hline 10a & $2.7\pm0.2$ & $2.7\pm0.2$ & $6.0\pm0.1$ & $8.3\pm0.2$ & $58.6\pm1.2$ & $51.6\pm1.9$ & $2.14\pm0.18$ & $1.90\pm0.44$ \\
\hline 10b & $2.7\pm0.3$ & $2.7\pm0.2$ & $6.5\pm0.2$ & $5.7\pm0.3$ & $57.0\pm2.2$ & $46.3\pm2.2$ & $2.47\pm0.26$ & $2.05\pm0.53$ \\
\hline 10c & $2.9\pm0.2$ & $2.9\pm0.2$ & $4.7\pm0.1$ & $5.1\pm0.1$ & $65.6\pm2.2$ & $51.7\pm3.4$ & $2.42\pm0.20$ & $2.22\pm0.46$ \\
\hline 11a & $2.6\pm0.3$ & $2.9\pm0.1$ & $7.2\pm0.1$ & $9.0\pm0.4$ & $55.3\pm2.0$ & $74.8\pm4.5$ & $3.28\pm0.25$ & $2.57\pm0.50$ \\
\hline 11b & $2.6\pm0.2$ & $2.6\pm0.3$ & $7.3\pm0.1$ & $7.9\pm0.3$ & $62.1\pm3.1$ & $76.2\pm3.2$ & $2.92\pm0.20$ & $2.97\pm0.58$ \\
\hline 12a & $3.0\pm0.2$ & $3.0\pm0.2$ & $10.6\pm0.2$ & $15.5\pm0.2$ & $64.7\pm1.0$ & $56.6\pm1.7$ & $2.10\pm0.19$ & $2.35\pm0.44$ \\
\hline 12b & $2.7\pm0.3$ & $2.6\pm0.1$ & $9.0\pm0.1$ & $14.5\pm0.2$ & $71.8\pm0.7$ & $61.9\pm0.9$ & $3.73\pm0.19$ & $3.11\pm0.44$ \\

\hline
    \end{tabular}
    \label{tab:result}
    }
\end{table}

\begin{table}[h]
    \centering
    \caption{Helioprojective coordinates (in arcsec) of the base of the selected loops in SDO/AIA, alongside the chosen spatial and temporal ranges for the estimation of velocity, oscillation amplitude, and damping length.}
    \vspace{0.3cm}
    \label{tab:slit}
    {\renewcommand{\arraystretch}{1.5}
    \begin{tabular}{|c| c| c| c|}
        \hline
        Loop No. & Coordinates of the loop base (arcsec) & Spatial range (Mm) & Temporal range (Min) \\
        \hline
        1a & $(-247.25, 208.35)$ & $0.43$--$5.61$ & $57$--$80$ \\
        2a & $(-96.14, 215.29)$ & $0.86$--$12.08$ & $0$--$80$ \\
        2b & $(-96.51, 210.55)$ & $1.29$--$6.47$ & $57$--$89$ \\
        3a & $(-96.00, -113.14)$ & $2.16$--$6.90$ & $2$--$55$ \\
        4a & $(-107.28, -164.91)$ & $1.73$--$7.34$ & $9$--$37$ \\
        5a & $(268.44, -137.80)$ & $2.59$--$10.79$ & $30$--$60$ \\
        6a & $(-426.79, -234.57)$ & $0.43$--$16.41$ & $20$--$65$ \\
        6b & $(-431.39, -237.54)$ & $1.73$--$10.79$ & $0$--$60$ \\
        6c & $(-434.70, -234.97)$ & $1.73$--$7.77$ & $10$--$85$ \\
        7a & $(246.69, -208.39)$ & $0.87$--$7.38$ & $0$--$15$ \\
        7b & $(241.32, -203.95)$ & $1.74$--$14.33$ & $47$--$59$ \\
        8a & $(192.15, -131.47)$ & $0.86$--$6.43$ & $43$--$55$ \\
        9a & $(-25.53, -152.47)$ & $0.86$--$5.57$ & $0$--$20$ \\
        10a & $(-113.40, 228.03)$ & $1.30$--$9.08$ & $25$--$55$ \\
        10b & $(-115.69, 230.25)$ & $1.73$--$8.65$ & $15$--$42$ \\
        10c & $(-114.26, 229.34)$ & $1.30$--$9.08$ & $0$--$59$ \\
        11a & $(-446.15, 418.07)$ & $0.86$--$9.94$ & $10$--$55$ \\
        11b & $(-442.84, 420.43)$ & $1.30$--$9.94$ & $30$--$46$ \\
        12a & $(638.44, -26.45)$ & $0.00$--$10.88$ & $40$--$60$ \\
        12b & $(637.17, -29.79)$ & $0.00$--$19.58$ & $27$--$59$ \\
        \hline
    \end{tabular}
    \label{tab:slit}
    }
\end{table}


\end{document}